\documentclass[a4paper,USenglish]{lipics-v2021}
\usepackage{amsmath,amssymb,amsthm}

\usepackage{fancyvrb}

\newif\ifpublish
\publishfalse  

\usepackage{xcolor}
\usepackage{xspace}
\usepackage{algorithm}
\usepackage{algpseudocode}
\usepackage{float}
\usepackage{cleveref}
\usepackage{booktabs}

\theoremstyle{plain}
\theoremstyle{definition}

\newcommand{\phasetwoA}{\textsc{Phase2a}\xspace}
\newcommand{\phasetwoB}{\textsc{Phase2b}\xspace}

\algnewcommand\algorithmicupon{\textbf{upon}}
\algnewcommand\algorithmicendupon{\textbf{end~upon}}
\algdef{SE}[UPON]{Upon}{EndUpon}[1]{\algorithmicupon\ #1\ \algorithmicdo}{\algorithmicendupon}

\newcommand{\FP}{FP\xspace}
\newcommand{\FFFP}{Fast-eAID\xspace} 

\newcommand{\safeadopt }{Safe-Adopt\xspace}
\newcommand{\eAID}{eAID\xspace}
\newcommand{\fq}{\left\lceil 3f/2 \right\rceil + 1}
\newcommand{\EF}{EF\xspace}
\newcommand{\QF}{QF\xspace}
\newcommand{\FPA}{\phi\xspace} 

\newcommand{\omitit}[1]{}

\ifpublish
    \newcommand{\DM}[1]{}
    \newcommand{\Rithwik}[1]{}
    \newcommand{\Amit}[1]{}
\else
    \newcommand{\DM}[1]{{\color{blue} DM: #1}}
    \newcommand{\Rithwik}[1]{{\color{red} Rithwik: #1}}
    \newcommand{\Amit}[1]{{\color{purple} Amit: #1}}
\fi

\title{Fast Paxos meets Erasure-Codes and Elastic Quorums}
\author{Rithwik Kerur}{University of California, Santa Barbara, Santa Barbara, CA, USA}{rkerur@ucsb.edu}{https://orcid.org/0009-0000-4834-9445}{}

\author{Dahlia Malkhi}{University of California, Santa Barbara, Santa Barbara, CA, USA}{dahliamalkhi@ucsb.edu}{https://orcid.org/0000-0002-7038-7250}{}

\author{Amit Wieder}{University of Colorado, Boulder, CO, USA}{wiederamit@gmail.com}{}{}

\authorrunning{R. Kerur, D. Malkhi, and A. Wieder}
\Copyright{Rithwik Kerur, Dahlia Malkhi, and Amit Wieder}
\date{August 2026}



\begin{document}
\nolinenumbers
\maketitle
\begin{abstract}
Erasure coding can substantially reduce the bandwidth and storage costs of distributed consensus, and dual-path protocols are a particularly natural fit for it. In such protocols, a fast one-round-trip path operates under favorable conditions while a classic multi-round path provides a safety net under contention or failure. Because the fast path already waits for a larger quorum, it can send less data to each acceptor.

We present Fast-eAID, the first crash-fault-tolerant consensus protocol that brings erasure-coded dispersal and elastic quorums to the dual-path setting. Built on Fast Paxos, Fast-eAID commits in a single round trip on the fast path, with clients proposing directly to acceptors, and falls back to a leader-driven classic path under contention or failure. By incorporating eAID, an asynchronous dispersal scheme, Fast-eAID enables seamless switching between the two paths without re-encoding. As an added benefit, it supports post-dissemination pruning for optimal long-term storage.

The principal technical contributions are two-fold. First, elastic quorum selection lets every proposer independently choose its quorum size per proposal, trading per-acceptor data volume against the number of responses it must await, with no bookkeeping or metadata overhead. This doubles down on the performance benefits already afforded by the fast path, reducing communication by a factor that grows with quorum size. Second, elastic quorums require a substantive change at the heart of consensus safety. Fast-eAID introduces a ``safe-adoption'' criterion that governs when a leader may adopt or override a coded value whose fragments may be dispersed across rounds with differing quorum sizes. We prove its correctness and establish the underlying algorithmic foundations.

We evaluate Fast-eAID analytically, deriving the communication, storage, and latency costs of each path against Classic and Fast Paxos, and via Monte Carlo simulation under a geo-distributed network model. In a cluster of 11 acceptors tolerating 5 failures, Fast-eAID commits at the same latency as Fast Paxos while incurring one third of the communication cost, or one fifth when a proposer widens its quorum to the full cluster. Under proposer collisions, it commits at half the communication cost of Fast Paxos.
\end{abstract}

\vspace{1em}
\par\bigskip
\clearpage
\setcounter{page}{1}
\section{Introduction}

Erasure coding (EC) can substantially reduce the bandwidth and storage costs of distributed consensus, thereby improving overall performance. Despite these advantages, incorporating EC into dual-path consensus has, to our knowledge, never been explored. This paper investigates this opportunity by incorporating EC into protocols such as Fast Paxos (\FP)~\cite{FastPaxos}.

Briefly, \FP accelerates Paxos by letting clients write their requests directly to the $2f+1$ acceptors, bypassing the leader that ordinarily relays them and saving one message latency on the critical path of a commit. In exchange, a client must hear back from a larger \emph{fast quorum} of $\fq$ replicas rather than a simple majority of $f+1$, and when a fast round fails to reach a decision (e.g., due to client collisions), a leader-driven classic round resolves the contention.

This paper introduces \textbf{\FFFP}\footnote{AID stands for Asynchronous Information Dispersal, 'e' for elasticity and the specific eAID scheme employed, and Fast stands for the fast path of \FP.}, 
an enhancement of \FP with EC and elastic quorums. 
\FFFP amplifies the advantage of the \FP fast path: fast quorums not only bypass the leader, but also enable more efficient data dissemination.
The new protocol embodies two principal technical ingredients, each of which may be of independent interest:

\medskip
\textbf{Fast Path with EC.}
The first technical contribution in \FFFP is incorporating EC dissemination into \FP.
The fast path waits for a larger quorum of acceptors to respond, and can therefore send less information to each acceptor, effectively doubling down on performance benefits.

The challenge is switching from the fast to a classic path. This may require the leader to reconstruct and recode the original content. 
Rather than using different coding schemes for the two paths, \FFFP uses a recent method called eAID~\cite{eAID}, allowing seamless switching between the two quorum sizes. Using eAID, a sender disperses its proposal coded into fragments, the same threshold $f+1$ of which are required to reconstruct the message no matter which quorum is used. Only the \textbf{count} of fragments sent to each acceptor changes for different quorum sizes. The fast path simply requires fewer fragments per acceptor than the classic one.
A sender that waits for $q$ acceptors to respond knows that at least $q-f$ of them survive any $f$ failures. These $q-f$ acceptors must together hold $f+1$ fragments, so each needs only $\lceil (f+1)/(q-f) \rceil$ of them. For example, with $N = 11$ and $f = 5$, a classic quorum of $6$ leaves a single survivor, which must hold all $6$ fragments, a full copy. A fast quorum of $9$ leaves $4$ survivors, so $2$ fragments each suffice.

\medskip
\textbf{Elastic Quorums.}
The second contribution allows elastic, sender-specific quorum selection, e.g., based on an estimate of a responsive quorum.
On the fast path, proposers may choose any quorum size satisfying the safety requirement $\geq \fq$. On the classic path, leaders may choose any quorum size $\geq (f+1)$. A leader that re-proposes a value some acceptors already hold may not choose a larger quorum than one with which that value may have committed. The motivation for choosing a quorum larger than the minimum required for safety is, again, to reduce communication costs.
The tradeoff is that larger quorums allow less data to be disseminated to each acceptor, but require waiting for more responses.
The number of fragments sent per acceptor makes their quorum selections known to learners and future leaders.

Putting elastic quorums together with 
eAID dissemination has an additional benefit of allowing \textit{post-dissemination pruning}: 
if a proposer originally disseminates to a quorum of size $q$, and later more than $q$
responses arrive, then 
acceptors can reduce persistent storage post-dissemination by simply evicting fragments.
This is safe without any assumption about later failures. Once $q' > q$ acceptors are known to hold fragments, at least $q'-f$ of them survive any $f$ failures. So each acceptor can keep only $\lceil (f+1)/(q'-f) \rceil$ fragments and the value remains recoverable. 

Importantly, both ingredients can be done without any bookkeeping or meta-information overhead.


\subsection{The Leader \safeadopt Criterion} 
\label{sec:safeadopt}

The key technical challenge in combining EC dissemination with elastic quorums is the safety rule used by leaders to select values to propose. Elasticity requires a substantive change at the heart of consensus safety. The reason is subtle, as explained below. This paper provides an algorithmic foundation for combining erasure-coded
dissemination with elastic quorum sizes, results that may be of broader
relevance to related work~\cite{CRaft, HRaft, FlexRaft, hu2025crossword,
eAID}.\footnote{In the course of this work, we identified and communicated
safety findings to the authors of several of these works; in all cases, the issues
were acknowledged.}

Specifically, when a leader enters a new round, it must determine whether a lower round may still commit a value. To this end, it queries $f+1$ acceptors for their highest previous accept votes. In Paxos and \FP, the safe-adoption criterion (\textit{\safeadopt}) depends only on the highest-round votes found among these $f+1$ acceptors.

This criterion no longer works with EC proposals and elastic quorums. The highest-round vote may identify which proposal is safe to adopt. However, the data needed to reconstruct that proposal may be dispersed across several previous rounds. Moreover, some schemes may disseminate data using different, incompatible codewords whose fragments cannot be combined.

More concretely, consider five acceptors $a_0, \ldots, a_4$ with $f = 2$, so any $f+1 = 3$ fragments rebuild a value. In round $1$, a proposer sends $v$ to all five acceptors with one fragment each. Acceptors $a_0$, $a_1$ and $a_2$ vote for $v$, and then the proposer fails. The leader of round $2$ hears from $a_0$, $a_1$ and $a_2$, and rebuilds $v$ from their three fragments. It proposes $v$ again, this time to a quorum of four, so each acceptor gets two fragments. Meanwhile, $a_3$ and $a_4$ have not joined round $2$, so they still vote in round $1$. Now all five acceptors have voted for $v$ in round $1$, so $v$ commits in round $1$. A client may even learn this commit. The leader of round $2$ reaches only $a_0$ before it also fails. In a standard acceptor, a new vote replaces the old one. So $a_0$ discards its round-$1$ fragment and keeps its two round-$2$ fragments.

Now the leader of round $3$ hears from $a_0$, $a_3$ and $a_4$. The highest round it sees is $2$. Only $a_0$ voted in round $2$, and its two fragments cannot rebuild $v$. The round-$1$ votes from $a_3$ and $a_4$ carry only two fragments as well. So neither round alone can rebuild $v$. If the leader treats $v$ as uncommitted and proposes another value, it breaks safety, because $v$ committed in round $1$. Together, the two rounds hold four fragments, which is enough to rebuild $v$. But with general EC schemes, rounds $1$ and $2$ may use different codewords whose fragments cannot be combined.
Thus, existing art no longer suffices.

\FFFP resolves both issues. First, it uses eAID, which guarantees that combining fragments across rounds for reconstruction is possible. As for \safeadopt, \FFFP introduces the following modified criterion. After contacting $f+1$ acceptors, the leader identifies the value $v$ with the highest vote round $r$. If there are sufficiently many fragments from \textbf{any} rounds to reconstruct $v$, then $v$ may still commit at or before round $r$. The leader must therefore reinforce $v$. Otherwise, if the highest-voted proposal $v$ cannot be reconstructed, then $v$ can no longer commit through round $r$, and the leader may safely override it. \Cref{sec:protocol} provides the details.

\section{Background}
\label{sec:background}

\subsection{Fast Paxos}
Distributed consensus is the problem of reaching agreement despite failures. It is fundamental to modern distributed systems, with applications ranging from distributed locking and atomic broadcast to strongly consistent key-value stores and state machine replication\cite{SMR}. Lamport’s Paxos algorithm~\cite{Paxos98} is a seminal solution to this problem and has since become a foundation for teaching, research, and practice.
In Paxos, there are three main actors: \textit{proposer}, \textit{acceptor}, and \textit{learner}\footnote{Typical deployments co-locate all kinds of actors in each machine.}. Proposers try to commit values to a growing sequence; the acceptors are responsible to accept values under certain conditions; and the learners are responsible to handle the sequence of chosen values. The Paxos protocol proceeds round by round, each round coordinated by a pre-designated leader who can be thought of as a special proposer.
To support $f$ failed machines, we need $f+1$ proposers, $2f+1$  acceptors, and $f+1$ learners.   

Fast Paxos (\FP) is a classic method for accelerating Paxos. It allows clients to submit requests by communicating directly with acceptors, rather than coordinating through a leader. 
Compared with Paxos, \FP cuts the number of network hops necessary to commit a decision by one: in Paxos, a commit decision incurs $3$ message latencies in the good case: proposer $\rightarrow$ leader, leader $\rightarrow$ acceptors, acceptors $\rightarrow$ learners; in an \FP fast round, the good case is proposer $\rightarrow$ acceptors, acceptors $\rightarrow$ learners. To achieve this speedup, proposers must complete their requests using \textit{fast quorums} of size $\fq$ rather than classic majorities. If the fast path fails, a \textit{classic} round employing \textit{classic quorums} of size $f+1$ is used for progress. 

\FP decides a sequence of values, one per \emph{slot}. Before clients can propose fast into a round other than the first, the leader of that round must run Paxos phase 1. The leader runs phase 1 at once for every slot whose outcome it has not learned. A single message announces the new round for all these slots. Acceptors report their votes in each of them. In almost all of these slots no acceptor has voted, so the leader opens them all for fast proposing, again with a single message. So the cost of phase 1 is paid once per leader and is shared by all later decisions.

\FP is beneficial when: (i) clients are naturally staggered and do not conflict with one another in submitting request to the same consensus slot, and (ii) the number of failures in the system is low, and the enlarged quorums are not a hindrance.

\subsection{Erasure-coded dispersal}
\label{sec:ec}
\eAID~\cite{eAID} is an elastic dispersal protocol that builds on standard IDA~\cite{Rabin}. In standard dispersal, a value $v$ is encoded so that any $f+1$ fragments rebuild it, and each node gets one fragment. In \eAID, the sender chooses how many nodes, $q$, it will wait for, and gives each node as many fragments as that choice needs. Our protocol relies on three properties of \eAID.
\begin{enumerate}
  \item \emph{Threshold.} Any $f+1$ distinct fragments of $v$ rebuild $v$, whatever $q$ the sender chose. A sender that waits for $q$ nodes can count on only $q-f$ of them surviving. So it gives each node $\FPA(q) := \lceil (f+1)/(q-f) \rceil$ fragments, and any $q-f$ of them hold $f+1$ fragments between them. For example, with $f = 5$, quorums of $6$, $9$ and $11$ give each node $6$ fragments (a full copy), $2$ (a third) and $1$ (a sixth).
  \item \emph{Disjointness.} With $N=2f+1$ nodes, node $a_i$ only ever receives fragments with indices $i, i+N, i+2N, \ldots$. So fragments held by different nodes are always distinct.
  \item \emph{Determinism.} Fragment $j$ of $v$ is the same no matter who generates it or in which round. So fragments of $v$ received in different rounds, from different senders, can be pooled to rebuild $v$.
\end{enumerate}

The sender selects its quorum based on its estimate of the responsiveness of the
cluster, which it can discern from prior messages or heartbeats. A sender that heard
from every node in its last attempt may pick a large $q$, spreading fewer
fragments to more nodes and paying less in bandwidth and storage, while one
expecting stragglers picks a small $q$ and sends more fragments to each, so that
the value can be recovered from the few responses it expects to receive.

Because all fragments of \eAID are distinct, eAID supports simple post-dissemination \textit{pruning}: whenever a node learns that more responses than the original $q$ have arrived, it can reduce its local store by  deleting fragments. 

\paragraph*{Erasure Code.}

We use a systematic $(k, p)$ Reed--Solomon~\cite{Reed-Solomon} code. Data is split into $k$ data shards and
extended with $p$ parity shards, and any $k$ of the $k+p$ fragments reconstruct
the content.We use $k = f+1$. It is the smallest $k$ that is optimal for the widest quorum. A quorum of $N = 2f+1$ leaves $f+1$ survivors, which must hold $|v|$ between them, so each must store at least $|v|/(f+1)$. With $k = f+1$ each survivor holds exactly one fragment of this size.
Every
fragment is tagged with $h(v)$, a collision-resistant hash of the value, which
lets a leader group votes by value without reconstructing anything.

\section{Problem}
\label{sec:problem}
We will consider the classical \textit{partially synchronous} model with $f < N/2$ benign failures. More specifically, the system consists of $N$ nodes interconnected via point-to-point message passing, such that $f < N/2$ nodes can crash. We will assume static membership such that once the protocol has started, no nodes will join or leave the system, besides the nodes that fail. Once a node fails, it will not recover and start participating in the protocol again. We will assume that links between non-faulty nodes are reliable, and that
messages sent between non-faulty nodes are eventually delivered. We assume there is an unknown \emph{Global Stabilization Time} (GST) such that
before GST, message delay is unknown and unbounded, but finite. After GST every message
between non-faulty nodes is delivered within a known bound $\Delta$. Neither GST
nor its occurrence is known to any node. 

On the fast path a client proposes directly to acceptors, and acts as a
proposer. We use the terms clients and proposers interchangeably. Clients are
correct but may crash, and we assume nothing about how many there are or when
they propose. Clients may propose concurrently for the same slot, and a client
that crashes mid-proposal may leave its value with only a subset of acceptors. We
additionally assume that a client is informed about the state of the system and
well behaved. It knows the set of acceptors, which node is the current leader,
and the slot it is proposing into together with the round currently open for that
slot. It does not deliberately contend for a slot another client is proposing
into, although collisions may still arise when two proposals reach different
acceptors in different orders. It sends its full proposal to the leader as a fallback, when the round is
not open for fast proposals or when its fast proposal fails to commit, so that
the leader can propose the value on its behalf in the classic path.

We aim to achieve consensus over a sequence of slots, each holding a decided
value, so that the committed values form a totally ordered log. Within each slot,
nodes proceed through a sequence of rounds until the slot is decided. A round is
either a fast round, in which clients propose directly to acceptors, or a
recovery round, in which the leader proposes a single value on their behalf.
A round may fail to decide because two clients propose conflicting values into
the same slot, because the leader crashes, or because asynchrony leaves
acceptors slow or unreachable, and the protocol then retries the slot in the next
round. As in Multi-Paxos~\cite{Paxos-Simple}, a leader that has completed the first
phase retains its round across subsequent slots, so in the common case only the
second phase is executed per slot.

Through our protocol we aim to provide the following properties.
\textbf{Validity:} if a value $v$ is decided in slot $s$, then some client proposed $v$ for $s$.
\textbf{Agreement:} no two nodes decide different values for the same slot.
\textbf{Total order:} decided values form a totally ordered log that is consistent across all
correct nodes.
\textbf{Data availability:} if a value $v$ is decided in slot $s$, then the fragments held by
correct acceptors suffice to reconstruct $v$.
\textbf{Liveness:} if a correct client proposes a value for slot $s$, then $s$ is eventually
decided.

\noindent
We now move on to the metrics we aim to optimize for. 

We define \textbf{commit latency} as the elapsed time between a client
initiating dissemination of a message and that client learning the message
has been committed. We measure from the client's perspective because this is
where the benefit of the fast path appears: bypassing the leader removes
a network hop from the critical path, a saving that is invisible if we measure from the perspective of the leader. 

We define \textbf{dispersal cost} as the total bytes transmitted to commit one
value. This is where the benefit of erasure coding appears. A
client committing with quorum $q$ sends each acceptor $|v|/(q-f)$ bytes rather
than the full $|v|$, a saving of a factor of $q-f$ over replication to the same
quorum. The saving exists only because fast quorums are large: a classic
majority leaves a single acceptor after $f$ crashes, forcing $q - f = 1$ and
recovering full replication.

\section{Protocol} \label{sec:protocol}

The overall protocol structure of \FFFP borrows closely from \FP. 
As in \FP, the protocol operates in increasing rounds, each having a leader known to everyone.
A round other than the first is open for fast proposing only after its leader runs phase 1 and sends $ANY$. Acceptors reject fast proposals for any other round.

\FFFP deviates from \FP in two ways. First, where a \FP proposer sends its value
to all acceptors, a \FFFP proposer disseminates EC fragments coupled with a hash of the full value for reference.
Second, where \FP fixes the quorum size of a fast round ($\fq$) and a classic
round ($f+1$), in \FFFP every proposer chooses its own, subject to
$\geq \fq$ for fast quorums and $\geq f+1$ for classic ones.

Some notation is useful putting these two together. 
To spread an erasure-coded value to a quorum of $q$ of acceptors via eAID, a sender disseminates $\FPA(q) := \lceil\frac{(f+1)}{(q-f)}\rceil$ fragments per acceptor. 
A fast proposal uses a quorum of at least $\fq$, so a fast vote carries at most $\FPA(\fq)$ fragments. A vote with more fragments comes from the leader, so it needs no fast-quorum floor. Given $\phi$ fragments per voter, the number of votes needed to commit is $\QF(\phi) := \max\{\lceil\frac{f+1}{\phi}\rceil + f,\ \fq\}$ if $\phi \leq \FPA(\fq)$, and $\QF(\phi) := \lceil\frac{f+1}{\phi}\rceil + f$ otherwise. The first term is the number of voters needed so that, after any $f$ of them fail, the rest still hold $f+1$ fragments. The floor $\fq$ applies only to votes that may be fast. A fast commit needs a fast quorum, so that a later leader finds only one value it can rebuild. Rounding can make the first term smaller than $\fq$. For example, with $f = 5$ a fast vote from a quorum of $9$ carries $2$ fragments, and the first term is only $8$.
We also denote $\EF(\phi) = \QF(\phi)-f$,
the minimum number of acceptors holding sufficient fragments for reconstruction.
\Cref{tab:glossary} provides a glossary of data structures and notations.

\input{algorithms/glossary}

\subsection*{Messages}
The protocol uses five message types. Each carries the round $b$ it belongs to.
A leader opens round $b$ at slot $s$ with $\textsc{Phase1A}(b, s)$. An acceptor answers with $\textsc{Phase1B}(b, s, vrnd[a][s], val[a][s], frags[a][s])$.
A client proposes fast with $\textsc{ClientFast}(b, s, h, F)$. Here $s$ is the slot, $h$ is the hash of the proposed value, and $F$ is the set of fragments meant for the receiving acceptor.
A leader proposes with $\textsc{Phase2A}(b, s, h, F)$, with the same fields, or with $\textsc{Phase2A}(b, s, ANY)$ to open slot $s$ for fast proposing.
An acceptor votes with $\textsc{Phase2B}(b, s, h, F)$, where $F$ is the set of fragments it now stores for $h$.
A leader that takes over sends \textsc{Phase1A}, and later $ANY$, for every slot whose outcome it has not learned. Its messages for all these slots are batched into one message, and so are each acceptor's answers. The leader names the slots as every slot from some $s$ on, except those it has learned. An acceptor reports only the slots where it has voted, and a slot it does not mention has no vote. So each message is finite, even though there are infinitely many slots. Its size depends only on the slots the leader has learned and the slots where the acceptor has voted.


\subsection*{Initialization}

The protocol starts with an initialization of a round.

The designated leader for round $b$ sends a prepare message, $\textsc{Phase1A}(b, s)$, for every slot $s$ whose outcome it has not learned, and waits for $f+1$ responses. Acceptors respond with $\textsc{Phase1B}(b, s, \ldots)$. They promise not to participate in lower rounds at $s$, and report their last vote at $s$: its round, its hash, and the fragments they store. Once the leader receives $f+1$ responses for a slot, it can determine what value to propose there.
At the heart of protocol safety is a leader's criterion for choosing a safe value to adopt, \safeadopt (see~\Cref{sec:safeadopt}). The leader must re-propose the highest-round value reported to it whenever that value could still commit, and is otherwise free to propose a value of its own choosing. 

The special case that makes this algorithm fast is: if all values are safe for the leader to adopt, the leader can open the round for fast proposing. Acceptors that have received the leader's special value $ANY$ can now accept any value from any proposer. Some important things to note:

\begin{itemize}
  \item No initialization is needed for round 0, every slot starts open for fast proposing in round $0$.
  \item In almost every slot the leader has not learned, no acceptor has voted. The leader sends $ANY$ to all of these slots, batched into one message.
  \item The rest of the protocol is described below slot by slot. 
\end{itemize}


\subsection*{Dissemination}

Once a round has been opened as fast, a proposer may propose directly to
acceptors. With \FFFP\ the proposer is free to choose its own commit quorum size
$q$, subject only to the fast-path minimum $q \ge \fq$. 
The proposer sends a fast proposal for the round it has learned is open, carrying its $\FPA(q)$ fragments together with a hash of
the original value.

An acceptor $a$ accepts such a proposal exactly when
it has received $ANY$ for slot $s$ from the leader of that round, $\mathit{round} = rnd[a][s]$, and it has not yet voted at $s$ in that round. So it accepts only the first such proposal.
On accepting, $a$ sets $val[a] \leftarrow \mathit{value\_hash}$ and
$vrnd[a] \leftarrow \mathit{round}$, and broadcasts
\textsc{Phase2B}($b$, $\mathit{value\_hash}$, $\mathit{value\_fragments}$) as a
vote to the learners, including the leader of round $b+1$. The former may be able to
commit the value, while the latter needs these votes to drive a classic path should
round $b$ fail. Since every node is a learner, votes reach all nodes.

Certain practical considerations are worthy of noting. First, a per-round leader may be appointed to
collect votes and relay a single commit notification to learners, trading a
message delay for fewer messages. Second, clients may attach the leader's $\textsc{Phase2A}(b, s, ANY)$ to its fast proposal. The acceptor handles the attached message as if it came from the leader, before it handles the proposal. So an acceptor need not wait for the leader's $ANY$ to arrive.
We leave these out of the protocol description.
\subsection*{Learning}
Learners (including the leader of round $b+1$) collect votes, grouping them by their hash value, 
until one of two things happens.

\begin{enumerate}
\item \emph{Commit.} A learner observes some value's hash $h$ voted for in the same round by a set $S$ of
acceptors, each reporting at least $\phi_h$ fragments for the value, with
$|S| \ge \QF(\phi_h)$. 

\item \emph{Expiration.} The leader of round $b+1$ stops waiting for round $b$ after a timeout, before any value reaches its commit threshold. If it holds \textsc{Phase2B} votes from $f+1$ acceptors in round $b$ at that point, it uses them to enter round $b+1$ directly (see Entry below). Otherwise it runs phase 1 of round $b+1$.
\end{enumerate}

The commit threshold in case 1 requires no bookkeeping about which quorum the
original proposer selected: the number of fragments $\phi_h$ that each acceptor reports for $h$
is itself the announcement, from which learners can derive 
$\QF(\phi_h)$, the number of acceptors that must vote for $v$ before it may be committed.

In case 1 the value is committed and every learner learns it directly. A proposer
awaiting its own value learns it the same way. 

It is worth noting that it is possible for the leader of $b+1$ to detect a failure in round $b$ early.  
The leader can observe at least $\lceil\frac{f}{2}\rceil+1$ responses, such that for every hash value $h$ it obtains with $\phi_h$ fragments, there are $\EF(\phi_h)$ votes against it. Each of these values blocks the others from committing, even with all future acceptors' votes. We leave this optimization out of the code for simplicity.

\subsection*{Classic Path}
\label{sec:recovery}
Fix a slot, and let $b$ be a round that fails to commit at it. A classic round initialization is
carried out by some higher round $b' > b$. We write $\ell_{b'}$ for
the leader of round $b'$, derivable from the round number and known to all.

\subsection*{Entry}
If $b' = b+1$ and $\ell_{b+1}$ has already learned $f+1$ \textsc{Phase2B} messages from round $b$,
then it already holds everything the first phase would tell it. Additionally, the $f+1$ acceptors will not accept new values from round $b$, so there is no need to send them \textsc{Phase1A}($b+1$) and collect their \textsc{Phase1B} promises. It may skip
phase 1 of round $b+1$ and proceed directly to adoption. Borrowing from \FP, this optimized entry is called 
\emph{coordinated}. Otherwise the leader $\ell_{b'}$ runs
phase 1 of its own round, sending \textsc{Phase1A}($b'$) and collecting $f+1$
\textsc{Phase1B} responses. Either path leaves it with $f+1$ reports, each
carrying an acceptor's last voted round $vrnd[a]$, the hash $val[a]$ it voted
for, and the fragments it holds for that hash.

\subsection*{\safeadopt. }
Let $k$ be the highest round appearing among the responses, and consider only the
responses with $vrnd[a] = k$. For a candidate hash $h = val[a]$, $\textsc{canReconstruct}(h, S)$ returns the original value if pooling fragments of the value from the response set $S$ yield $f+1$ distinct fragments. 


The leader applies the following two rules \emph{in order}, adopting the first hash they yield (Algorithm~\ref{alg:coordinator}, lines~\ref{line:adopt-k} and~\ref{line:adopt-all}).
\begin{enumerate}
 \item  $\textsc{CanReconstruct}(h, M_k)$ holds using the set $M_k$ of responses with $vrnd[a] = k$.
 \item  $\textsc{CanReconstruct}(h, M)$ holds using the set $M$ containing \emph{all} $f+1$ responses. 
\end{enumerate}

The two conditions cover the two ways a value may still be committed. If some
value committed with a quorum $q$ in round $k$ itself, the $f+1$ responses intersect its quorum in
at least $q-f$ acceptors, so condition~(1) detects it. 
A value may also have committed in a round earlier than $k$, leaving its fragments scattered
across the rounds in which acceptors received them. Condition~(2) detects this,
since every response the leader sees points at $h$ and because higher rounds than the commit round may not decrease the number of fragments each acceptor stores, the pooled fragments
suffice to reconstruct it. When neither condition fires, no value can have
committed at or before round $k$, and the leader is free to propose any pending client proposal with hash $h$ for the current slot. 

If there is no proposal pending, the leader sends $ANY$ to acceptors without waiting for responses, thus opening the round for fast proposing.

\subsection*{Proposal.}
Having adopted $h$, the leader proposes it and is free
to choose any quorum size $q$ $\geq f+1$, up to a limit. Let $\phi_{\max}$ be the most fragments of $h$ held by any one response. The leader chooses $q \leq \QF(\phi_{\max})$ (Algorithm~\ref{alg:coordinator}, line~\ref{line:qbound}). $\QF(\phi_{\max})$ is the quorum that $h$ needs to commit when each voter holds $\phi_{\max}$ fragments. So the leader never uses a larger quorum than one with which $h$ may already have committed. Note that the fast-path minimum does not apply,
since the proposal now originates from the leader rather than a client. 
The limit keeps pruning safe. Pruning counts every acceptor that voted for $h$ in the round, and assumes that each of them holds enough fragments. Acceptors that already hold $h$ keep their fragments, so they may commit $h$ by themselves. Without the limit, acceptors new to $h$ would get only $\FPA(q)$ fragments, fewer than pruning assumes.
As before, the leader disseminates $\phi_{\ell} = \FPA(q)$ fragments per acceptor.
However, the leader only sends missing information: an acceptor already holding
$\phi_{h}$ fragments for $h$ keeps them and receives only the $\phi_{\ell} - \phi_h$ it
is missing; thus, acceptors holding none receive $\phi_{\ell}$ (Algorithm~\ref{alg:coordinator}, line~\ref{line:topup}, and Algorithm~\ref{alg:acceptor}, line~\ref{line:supplement}). This supplementing is sound
precisely because encoding is deterministic: the fragment a
leader generates now is the fragment the original proposer generated.

The leader waits to collect $\QF(\FPA(q))$ \textsc{Phase2B} responses for a certain period. If the period timer expires, it falls back to selecting $q = f+1$ and retries the same value.

\subsection*{Pruning}
A proposer that chose quorum $q$ sends $\FPA(q)$ fragments to each acceptor. This is enough to survive $f$ failures among the $q$ acceptors it waits for. Often more than $q$ acceptors end up voting for the same hash $h$. Once an acceptor learns that $h$ committed at slot $s$ in round $b$, and that a set $Q$ of acceptors voted for $h$ in round $b$, it knows that $|Q| - f$ of them survive any $f$ failures. These survivors need only $\FPA(|Q|)$ fragments each to hold $f+1$ fragments between them. So the acceptor keeps the first $\FPA(|Q|)$ of its fragments for $h$ and deletes the rest (Algorithm~\ref{alg:acceptor}, line~\ref{line:prune}). Acceptors prune on their own local views, and different acceptors may see different sets $Q$.

\paragraph*{Choosing the quorum size}
Each timeout switches to an option that needs fewer acceptors to respond, at the cost of extra latency or more data per acceptor: a stalled round is replaced by the next leader's round, a classic-path leader retries with the smallest quorum $q = f+1$, and a client whose fast proposal does not commit sends its full value to the leader, which keeps it as a \emph{pending proposal} (Algorithm~\ref{alg:client}). Proposers choose $q$ from their estimate of how many acceptors will respond in time (Section~\ref{sec:background}), and clients always try the fast path first.

\begin{algorithm}[t]
\caption{Acceptor $a$}
\label{alg:acceptor}
\small
\begin{algorithmic}[1]
\Statex \textbf{State:} per slot $s$, the highest round promised $rnd[a][s]$, the highest round voted in $vrnd[a][s]$ ($\bot$ if none), the hash voted for $val[a][s]$, and the fragments held $frags[a][s]$. Initially every slot is open for fast proposing in round $0$.
\Statex \textbf{Vote}$(b,s,h,F)$: $val[a][s] \gets h$, $vrnd[a][s] \gets b$, $frags[a][s] \gets F$, and \textbf{send} $\textsc{Phase2B}(b,s,h,F)$ \textbf{to} all nodes.

\Upon{receiving $\textsc{Phase1A}(b, s)$ from $l_b$ with $b > rnd[a][s]$}
  \State $rnd[a][s] \gets b$
  \State \textbf{send} $\textsc{Phase1B}(b, s, vrnd[a][s], val[a][s], frags[a][s])$ \textbf{to} $l_b$
\EndUpon
\Upon{receiving $\textsc{Phase2A}(b,s,h,F)$ from $l_b$ with $b \geq rnd[a][s]$}
  \State $rnd[a][s] \gets b$
  \State \textbf{if} $h = ANY$ \textbf{then} mark $s$ as open for fast proposing in round $b$
  \State \textbf{else if} $val[a][s] = h$ \textbf{then} \textbf{Vote}$(b,s,h,frags[a][s] \cup F)$\label{line:supplement}
  \State \textbf{else} \textbf{Vote}$(b,s,h,F)$\label{line:replace}
\EndUpon
\Upon{receiving $\textsc{ClientFast}(b,s,h,F)$ from a client with $b = rnd[a][s]$, $s$ open in round $b$, and $vrnd[a][s] < b$}\label{line:fast-vote}
  \State \textbf{Vote}$(b,s,h,F)$
\EndUpon
\Upon{having learned that $h$ committed at slot $s$ in round $b$, with $\textsc{Phase2B}(b,s,h,\cdot)$ received from a set $Q$ of acceptors}
  \State \textbf{if} $val[a][s] = h$ \textbf{then} keep the first $\FPA(|Q|)$ fragments in $frags[a][s]$ and delete the rest\label{line:prune}
\EndUpon
\end{algorithmic}
\end{algorithm}

\begin{algorithm}[!t]
\caption{Classic protocol by leader $l_b$ of round $b$, at slot $s$}
\label{alg:coordinator}
\small
\begin{algorithmic}[1]
\Statex Each response $m \in M$ comes from one acceptor and reports, for slot $s$, the round $m.vrnd$, the hash $m.val$ and the fragments $m.frags$ of that acceptor's last vote.
\Statex A new leader runs Init for every slot whose outcome it has not learned. Its messages for all these slots are batched into one message.
\Procedure{Init}{$b$} \Comment{upon expiring round $b-1$ without $f{+}1$ responses}
  \State \textbf{send} $\textsc{Phase1A}(b, s)$ \textbf{to} all acceptors
  \textbf{await }$M \gets$ $f{+}1$ $\textsc{Phase1B}(b,\cdot)$ responses 
  \State \Call{Propose}{$M$}

\EndProcedure
\vspace{0.5\baselineskip}

\Procedure{Coordinated}{$b$} \Comment{upon expiring round $b-1$ with $f{+}1$ responses}
  \State $M \gets f{+}1$ \textsc{Phase2B} messages learned from round $b{-}1$
  \State \Call{Propose}{$M$}
\EndProcedure
\vspace{0.5\baselineskip}

\Function{Adopt}{$M$} \Comment{returns a \safeadopt\ value}
  \State $k \gets \max_{m \in M} m.vrnd$
  \State \textbf{if} $k = \bot$ \textbf{then} \Return any pending client proposal for $s$ or $ANY$\Comment{$s$ never voted}
  \State $M_k \gets \{m \in M : m.vrnd = k\}$
  \State $H \gets \{m.val : m \in M_k\}$
  \ForAll{$h \in H$}
    \State \textbf{if} $(v \gets \Call{CanReconstruct}{h, M_k}) \neq \bot$ \textbf{then} \Return $v$ \Comment{use fragments from round $k$}\label{line:adopt-k}
   \EndFor
  \ForAll{$h \in H$}
    \State \textbf{if} $(v \gets \Call{CanReconstruct}{h, M}) \neq \bot$ \textbf{then} \Return $v$ \Comment{use fragments from all reported rounds}\label{line:adopt-all}
  \EndFor
  \State \Return any pending client proposal for $s$ or $ANY$
\EndFunction
\vspace{0.5\baselineskip}

\Procedure{Propose}{$M$}
  \State $v \gets \Call{Adopt}{M}$
  \State \textbf{if} $v = ANY$ \textbf{then send} $\textsc{Phase2A}(b, s, ANY)$ \textbf{to} all acceptors, and \Return
  \State $h \gets \Call{hash}{v}$
  \State $\phi_{\max} \gets$ the most fragments of $h$ held by any response in $M$ ($0$ if none)
  \State choose $q \geq f{+}1$, and $q \leq \QF(\phi_{\max})$ if $\phi_{\max} > 0$\label{line:qbound}
  \ForAll{acceptors $a_i$}
    \State $c_i \gets |m.frags|$ if $M$ holds a response $m$ from $a_i$ with $m.val = h$, else $0$\label{line:topup}
    \State $F_i \gets$ fragments $i + c_i N,\ \ldots,\ i + (\FPA(q){-}1)N$
    \State \textbf{send} $\textsc{Phase2A}(b, s, h, F_i)$ \Comment{supplements fragments already on $a_i$ to $\FPA(q)$}
  \EndFor
  \State \textbf{await} $\QF(\FPA(q))$ $\textsc{Phase2B}(b, s, h)$ responses
  \State \textbf{on timeout,} retry the same value with $q = f{+}1$
\EndProcedure
\end{algorithmic}
\end{algorithm}

\begin{algorithm}[!t]
\caption{Client}
\label{alg:client}
\small
\begin{algorithmic}[1]
\Procedure{FastPropose}{$v, s$}
  \State \textbf{wait until} round $b$ is known to be open as fast \Comment{leader broadcast, or any acceptor's report}
  \State choose $q \geq \lceil 3f/2 \rceil + 1$
  \State $p \gets \lceil (f+1)/(q-f) \rceil$
  \State $h \gets \mathit{hash}(v)$
  \State $\langle F_1, \ldots, F_q \rangle \gets$ disjoint $p$-fragment blocks of the $(f{+}1)$-of-$n$ encoding of $v$
  \State \textbf{send} $\textsc{ClientFast}(b, s, h, F_i)$ \textbf{to} acceptor $a_i$, for each $i \in \{1, \ldots, q\}$
  \State \textbf{wait for} a commit notification for slot $s$ \Comment{from any learner}
  \State \textbf{on} timeout, \textbf{send} full copy of $v$ to $\ell_{b'}$, for each round $b' > b$ it learns of, until $s$ is decided \Comment{a full copy, so the leader can reconstruct and propose $v$}
\EndProcedure
\end{algorithmic}
\end{algorithm}

\section{Correctness}
\label{sec:correctness}

\subsection{Safety Proof}

We prove safety for a single slot. The safety of the sequence follows. We defer Validity, Total Order, and Data Availability to Appendix \ref{app:suppProofs}.

\begin{lemma}[Unique Intersection]\label{lem:inter}
Suppose $v$ is committed in round $j$ with fragment count $\phi_v$, or equivalently a quorum $R$ with size at least $QF(\phi_v)$ voted $v$ in round $j$, each voter holding at least $\phi_v$ fragments. Let $Q$ be any set of
$\textsc{Phase1B}$ responses collected by a leader at a round $i > j$, with $|Q| \ge f+1$. Then the acceptors of $R$ in $Q$ hold at least $f+1$ distinct fragments of $v$. Furthermore, the round-$j$ votes in $Q$ carry fewer than $f+1$ fragments of any other value. 
\end{lemma}

\begin{proof}
    
By the commit rule, any $|R| - f$ acceptors of $R$ hold at least $f+1$ distinct fragments of $v$. The leader receives $|Q| \geq f+1$ \textsc{Phase1B} responses out of $2f+1$ acceptors, so $Q$ contains at least $|R| - f$ acceptors of $R$. Their fragments suffice to reconstruct $v$.
For any other value, consider two cases. If $\phi_v > \FPA(\fq)$, each vote in $R$ carries more fragments than a fast vote, so it answers the leader's \textsc{Phase2A}, and round $j$ is classic at this slot. In a classic round only the leader's value receives votes, because the leader sends one value per slot in a round, and acceptors accept fast proposals at a slot only in a round whose leader opened it with $ANY$ (Algorithm~\ref{alg:acceptor}, line~\ref{line:fast-vote}). If $\phi_v \leq \FPA(\fq)$, then $|R| \geq \fq$. An acceptor votes for at most one value per round, because it casts a fast vote only if it has not yet voted in that round (Algorithm~\ref{alg:acceptor}, line~\ref{line:fast-vote}). So at most $N - \fq = \lfloor f/2 \rfloor$ acceptors voted for other values in round $j$. Such votes exist only in a fast round, where each carries at most $\FPA(\fq) \leq 2$ fragments, so together they carry at most $2\lfloor f/2 \rfloor \leq f$ fragments.
\end{proof}

\begin{lemma}
\label{lem:fast-quorum-obstruction}
Let $S$ be a set of votes from some round from at least $\lceil f/2 \rceil + 1$ acceptors.
If every voted value-hash $h \in S$ with $\phi_h$ fragments per acceptor satisfies
$
  |\{v \in S : v \neq h\}| \;\geq\; \EF(\phi_h),
$
then no value-hash $h^*$ can be fast-committed.
\end{lemma}

\begin{proof}
Suppose for contradiction that some value-hash $h^* \in S$ is
fast-committed, i.e.\ has received at least $Q := \QF(\phi_{h^*}) =
\EF(\phi_{h^*}) + f$ votes among all $N$ acceptors. These are fast votes, so they carry at most $\FPA(\fq)$ fragments and $Q \geq \fq$.
By the fast-quorum size constraint, every fast quorum of size $Q \geq \fq$
satisfies
$
  2Q - f > N.
$
By hypothesis, there are at least $\EF(\phi_{h^*}) = Q - f$ votes in
$S$ for hashes other than $h^*$.
Since these $Q - f$ non-$h^*$ votes and the $Q$ votes for $h^*$ are
cast by distinct acceptors, the total number of acceptors that must have
voted is at least
$
  Q + (Q - f) \;=\; 2Q - f \;>\; N,
$
which contradicts the fact that there are only $N$ acceptors in total.
\end{proof}

\begin{corollary}\label{cor:saferound}
If $v$ is committed in round $j$, then no other value $v' \neq v$ is committed in round $j$.
\end{corollary}

\begin{proof}
If the round is open for fast proposing, then by Lemma~\ref{lem:fast-quorum-obstruction}, no two values may be committed. Otherwise, the leader proposes a unique value, and it is the only value that receives votes in round $j$ (see the proof of Lemma~\ref{lem:inter}).
\end{proof}

\begin{lemma}[Pruning safety]\label{lem:pruning}
Suppose a hash $h$ committed at slot $s$ in round $b$, and the acceptors holding fragments for $h$ prune according to the rule
$
  \phi(|Q_u|) \;=\; \left\lceil \frac{f+1}{|Q_u| - f} \right\rceil,
$
where $Q_u$ is the set of round-$b$ votes for $h$  that acceptor $u$ has observed. Then the value
behind $h$ remains reconstructable after any pattern of up to $f$ failures, regardless of how
acceptors apply the rule using their own local views.
\end{lemma}

\begin{proof}
Let $Q_{\mathit{hi}}$ be the set of votes corresponding to the largest count $|Q_{\mathit{hi}}|$
observed by any acceptor. Every surviving acceptor $u$ that has pruned did so on some local view
$|Q_u| \leq |Q_{\mathit{hi}}|$, retaining $\phi(|Q_u|)$ fragments. Since
$\phi(x) = \lceil (f{+}1)/(x-f) \rceil$ is non-increasing in $x$, a smaller local view leaves an
acceptor holding more fragments, so every surviving acceptor retains at least
$\phi(|Q_{\mathit{hi}}|)$.

After up to $f$ failures, at least $|Q_{\mathit{hi}}| - f$ acceptors of $Q_{\mathit{hi}}$ survive.
Fragments held by different acceptors are drawn from disjoint index sets
(\Cref{sec:background}), so the surviving fragments number
$
  S \;\geq\; \bigl(|Q_{\mathit{hi}}| - f\bigr) \cdot
  \left\lceil \frac{f+1}{|Q_{\mathit{hi}}| - f} \right\rceil
  \;\geq\; f+1,
$
which meets the Reed--Solomon decoding threshold of $f+1$.
\end{proof}

\begin{theorem}[Agreement]\label{thm:agreement}
If $v$ is committed in round $j$, then for every round $i \geq j$, no other value $v' \neq v$ is committed in round $i$.
\end{theorem}
\begin{proof}
The case $i=j$ is already covered in Corollary~\ref{cor:saferound}. 

\smallskip\noindent\textbf{Base, $i = j{+}1$.} 
Let $R$ be the commit quorum of $v$ in round $j$. By Lemma~\ref{lem:inter}, the acceptors of $R$ in the leader's quorum $Q$ hold at least $f+1$ distinct fragments of $v$, while the round-$j$ votes in $Q$ carry fewer than $f+1$ fragments of any other value. So the reconstruction condition fires on $v$ and only on $v$.

\smallskip\noindent\textbf{Step, $i > j{+}1$.} \textbf{IH}: Every round $y$ with $j < y < i$ was not opened for fast proposition, and any proposer acting in round $y$ proposed $v$.

Let $Q$ be round $i$'s Phase~1 quorum and $k = \max_{a \in Q} vrnd[a]$. Since $v$ committed at round $j$, there will be an intersection between $Q$ and $v$'s commit quorum, so $k\geq j$. If $k = j$, much like the base case, the round-$j$ votes in $Q$ hold at least $f+1$ distinct fragments of $v$, and fewer than $f+1$ of any other value. Condition 1 in \safeadopt detects this, and $v$ is proposed in round $i$. If $k > j$  by IH, any round $k > j$ is guaranteed not to be opened for fast proposition, and any proposer in that round proposed $v$. Therefore, all votes at round $k$ are guaranteed to be for $v$.  An acceptor that receives $v$ again adds the new fragments to the ones it holds (Algorithm~\ref{alg:acceptor}, line~\ref{line:supplement}), so it never loses fragments of $v$. Additionally, no round $y$ proposed any value other than $v$, and in these classic rounds an acceptor replaces its fragments only when it receives a different value (Algorithm~\ref{alg:acceptor}, line~\ref{line:replace}).
This leaves the original commit quorum from round $j$ holding $\phi_v$ of $v$'s fragments, unless they were pruned.
Using Lemma~\ref{lem:inter}, any $f+1$ quorum would be able to reconstruct $v$ before pruning, and by Lemma~\ref{lem:pruning} pruning still preserves reconstruction. 
Therefore, if $k>j$, a new leader would see that all round $k$ votes are for $v$ and $v$ can be reconstructed across all $f+1$ responses, which is condition 2 in \safeadopt, and therefore propose $v$ in round $i$. In the base case and in the step, Adopt returns $v$ at slot $s$, so round $i$ does not open $s$ for fast proposing.  
\end{proof}

\subsection{Liveness Proof} \label{sec:liveness}
In order to preserve liveness, the classic path for each slot must eventually propose a value to a classic quorum, preventing recurring fast-path livelock. Any leader may propose a new value for slot $s$ if there has already been a failed fast-path commit attempt for that slot, and may re-open succeeding slots that did not experience a fast-round failure for fast proposing, using its higher round number.

With this design, as is typical in the Paxos and \FP family, liveness is guaranteed under an \emph{eventual leader} ($\Omega$) assumption: eventually all correct participants (acceptors and leaders) spend a sufficiently long period in the same round as a known, correct leader~\cite{ChandraHadzilacosToueg1996}. We further assume that such a leader eventually has a value to propose; for this, clients must eventually send their requests to all potential leaders until their value is committed. Under these assumptions, we prove that every slot $s$ is eventually committed.

\begin{theorem}[Liveness]
Consider the lowest non-committed slot $s$. After GST, $s$ is decided within finite time. 
\end{theorem}

\begin{proof}
Let $r_{\ell}$ be a round after GST whose leader $\ell$ satisfies the eventual leader assumption and has something to propose. Such a round exists because every round expires within a finite time. By assumption, all correct acceptors and leaders remain in $r_{\ell}$ for the entire round period, neither expiring it nor promising to enter a higher round. When $\ell$ enters $r_{\ell}$ it therefore completes phase~1 with $f+1$ acceptors. If a decision may still be reached in any round lower than $r_\ell$, case~1 fires and the leader adopts it; otherwise the leader adopts its own proposal. In both cases the leader completes phase~2 with a classic quorum of $f+1$ acceptors, which suffices since $\QF(f+1) = f+1$, driving a decision without interruption from a higher round.
\end{proof}

\section{Evaluation}
\label{sec:evaluation}

\begin{table}[t]
\makeatletter
\begingroup
\let\@classz\@classzold
\scriptsize
\centering
\caption{Decision complexities for $N = 11$, $f = 5$. Storage is per acceptor;
communication is from a proposer's request until a decision. Collision rows are
fast rounds at $q = 9$ in which two proposers split the acceptors and the leader
recovers one value.}
\label{tab:cost}
\begin{tabular}{@{}ll c c c@{}}
\toprule
Protocol & Quorum $q$ & Storage per acceptor & Communication & Latency \\
 & & ($\times |v|$) & ($\times |v|$) & (delays) \\
\midrule
Classic Paxos          & $6$ & $1$ & $13$ & $3$ \\
Fast Paxos             & $9$ & $1$ & $18$ & $2$ \\
Fast Paxos, collision  & $9$ & $1$   & $28$ & $4$ \\
\addlinespace
\FFFP, recovery round & $6$  & $1$   & $13$   & $3$ \\
\FFFP, fast round     & $9$  & $1/3$ & $6$    & $2$ \\
\FFFP, fast round     & $11$ & $1/6$ & $11/3$ & $2$ \\
\FFFP, collision       & $9$ & $1/3$ & $10$ & $4$ \\
\addlinespace
\FFFP, after pruning  & any  & $1/6$ & ---    & --- \\
\bottomrule
\end{tabular}
\endgroup
\makeatother
\end{table}
This section provides both an analytical evaluation and empirical study of the communication, latency and storage
complexities of \FFFP\ in various settings, and compares it with Classic and Fast
Paxos. 

\subsection{Analytical} 
\label{sec:eval-analytic}

We analyze the communication and latency measures from when a proposer initiates a request until a decision is reached; the first phase is ignored in all algorithms, and assumed to have been completed for the slot, as it is in the common case of a stable leader.
Data is measured in multiples of the value size $|v|$, 
ignoring fixed-size metadata messages carry, which is independent of $|v|$ and identical across protocols. 
Latency is counted in message delays along the critical path of a single decision.

The analysis focuses messages transmitted in the critical path to a decision, and ignores any extraneous protocol communication. 
Specifically, proposals and \phasetwoA messages are sent only to a quorum; we count the votes delivered to a single learner;
in collision scenarios, messages by both proposals are counted, since the leader must receive votes for both before it can conclude that neither one may commit; in collision scenarios, the leader is considered the learner. 

Table~\ref{tab:cost} exemplifies the analysis below for a cluster of $N = 11$
acceptors, where the value is encoded with $k = f{+}1 = 6$ data shards so a
fragment is $|v|/6$, a classic quorum is $f+1 = 6$ and the fast-quorum floor is
$\fq = 9$. Classic Paxos pays a hop to the leader, a \phasetwoA
to a classic quorum and \phasetwoB from the quorum to learners, or $1 + (f{+}1) + (f{+}1) = 13$ times
$|v|$. Fast Paxos removes the hop to the leader and so saves a message delay, but
it must reach a fast quorum and learn from one, giving $\fq + \fq = 18$ times $|v|$. \FFFP\ uses the same optimization and additionally varies how
much data each message carries. A proposer committing with quorum $q$ sends each
acceptor $\phi(q) = \lceil (f{+}1)/(q{-}f) \rceil$ fragments, that is
$\phi(q)\,|v|/6$ bytes. At $q = 9$ we have $\phi(q) = 2$, so each message carries
$|v|/3$ and the two legs cost $(\fq + \fq)/3 = 6$ times $|v|$, against Fast Paxos's $18$ at
the same latency. A proposer that expects every acceptor to respond widens to
$q = 11$, where $\phi(q) = 1$, each message carries a single fragment, and the
cost falls to $(q + q)/6 = 11/3$ times |v|. The tradeoff is therefore
responsiveness against bandwidth rather than quorum size against bandwidth. A
leader recovering with a classic quorum incurs an extra message delay, since the
value travels through it, and costs exactly what Classic Paxos does. Pruning removes the gap between
quorum choices, because once late responses arrive every acceptor retains a
single fragment and long-term storage settles at $|v|/6$ per acceptor whatever
quorum the proposer originally chose.

The two collision rows show what happens when two proposers write conflicting
values into the same fast round. Each proposer disseminates to $ft = \fq - f = 4$
acceptors, so the two disseminations cost $2ft = 8$ messages. Those acceptors
then vote, and the leader must receive $ft$ votes for each of the two values
before it can conclude that neither will reach its threshold, which is another
$2ft = 8$ messages. Having detected the collision, the leader adopts one of the
two values and resurrects it. Fast Paxos relays the full value to a classic quorum, costing $f{+}1 = 6$,
and commits when $f{+}1 = 6$ votes return, for
$2ft + 2ft + (f{+}1) + (f{+}1) = 28$ times $|v|$. \FFFP\ pays the same message
counts on the first two legs, but each message carries a third of the payload. The classic
leader may elect to choose a wider quorum $q' = \fq$ , which keeps $\phi(q') = 2$ fragments
per message, and because it already knows of $ft$ acceptors holding fragments it
relays to only $\fq - ft = 5$ more, after which the round commits on $\fq = 9$
votes. That is $(2ft + 2ft + (\fq - ft) + \fq)/3 = 10$ times $|v|$. Flexible
quorums let the leader trade a wider quorum for smaller messages, an exchange
unavailable to a protocol that can only send whole values.

\begin{figure}[t]
    \centering
    \includegraphics[width=0.85\linewidth]{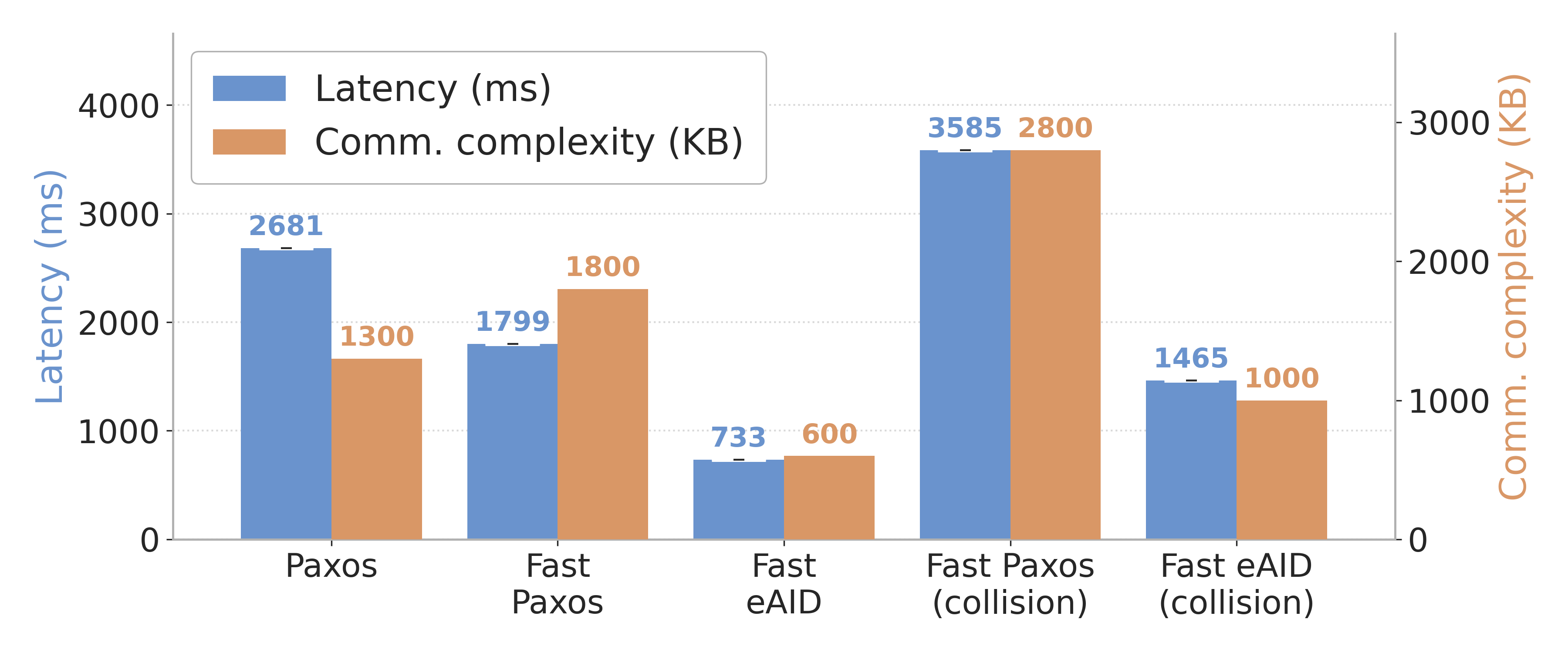}
    \caption{Monte Carlo simulation of five protocol scenarios
             ($N{=}11$) under a
             geo-distributed network model ($A{=}80$\,ms,
             $B{=}8\,\mu\text{s/byte}$, log-normal jitter
             $\mu{=}15$\,ms, $|v|{=}100$\,KB, $10^5$ trials).
             Blue bars: average time to completion (ms, left axis);
             orange bars: total bytes transmitted (KB, right axis).
             Error bars show 95\% confidence intervals; white tick
             marks indicate the interquartile range.
             }
    \label{fig:geo-decentralized-n11}
\end{figure}
\subsection{Geo-distributed Simulation}
\label{sec:eval-sim}

We evaluate end-to-end replication of a value $v$ of size $|v| = 100$\,KB for the same scenarios as above 
via Monte Carlo simulation ($10^5$ trials) under a geo-distributed network model. The simulation demonstrates realistic latency payoffs in trading larger quorums for smaller payloads, under realistic network conditions.
One-way transmission delay for a message of $s$ bytes between any two
nodes is modeled as $A + B \cdot s + X$, where $A = 80$\,ms captures
the base cross-continent latency, $B = 8\,\mu\text{s/byte}$ models
bandwidth contention on a shared 1\,Gbps WAN link, and $X$ is drawn
from a log-normal distribution with mean $\mu = 15$\,ms to capture
queueing and jitter.
At $|v| = 100$\,KB, the bandwidth term dominates, contributing up to
$800$\,ms per hop.

The simulation uses the same quorum sizes as Table~\ref{tab:cost}. Paxos and the \FFFP\ recovery round use the classic quorum $f+1 = 6$. Fast Paxos and \FFFP\ use the minimum fast quorum $\fq = 9$, so each \FFFP\ acceptor receives $\FPA(9) = 2$ fragments. In the collision scenarios, the \FFFP\ leader resurrects the value with $q' = 9$ as in Section~\ref{sec:eval-analytic}.

For each scenario we record (i)~the average time to completion, defined
as the moment the required quorum of messages arrives at the single learner,
and (ii)~the minimum total bytes transmitted across all hops up to that point.

\FFFP achieves the lowest latency and lowest communication cost in
both the collision-free and collision cases, owing to the $3\times$
reduction in per-hop data volume that renders the dominant bandwidth term
proportionally smaller at every hop.

\section{Related Work}
\label{sec:related}

\textbf{Foundations of consensus.}
Fischer, Lynch, and Paterson~\cite{FLP85} proved that deterministic
consensus is impossible in a fully asynchronous system with even a single
crash failure.
Dwork, Lynch, and Stockmeyer~\cite{DLS88} introduced the \emph{partial
synchrony} model, showing that consensus is achievable once message delays
are eventually bounded, establishing the theoretical basis for all practical
crash-fault-tolerant protocols.
Lamport~\cite{Paxos98,Paxos-Simple} introduced \emph{Paxos}, a two-phase
protocol that tolerates any minority of crash failures under partial
synchrony; Raft~\cite{Raft} is a widely deployed, equivalent formulation
designed for understandability.

\textbf{Fast Paxos and its descendants.}
Lamport's \emph{Fast Paxos}~\cite{FastPaxos} reduces commit latency from
two round-trips to one when there are no conflicts, at the cost of a larger
fast quorum ($\lceil 3N/4 \rceil$ acceptors instead of a simple majority).
Subsequent work builds on this idea in several directions:
\emph{Generalized Paxos}~\cite{GenPaxos} extends the fast path to
sequences of commutative commands;
\emph{EPaxos}~\cite{EPaxos} achieves one-round-trip commits via dependency
tracking among concurrent proposals;
and \emph{Caesar}~\cite{Caesar} combines fast-path commits with a
conflict-resolution mechanism to achieve high throughput without sacrificing
one-round latency.
\emph{Fast Flexible Paxos}~\cite{FFPaxos} further relaxes the quorum
intersection requirements of Fast Paxos by decoupling the quorums used in
phases~1 and~2; a larger phase-1 quorum in recovery permits a smaller fast
quorum in phase~2.

\FFFP builds on \FP, adding erasure coding and quorum elasticity.
It is orthogonal and compatible with Fast Flexible Paxos: using enlarged
phase-1 quorums can decrease the \FFFP minimal fast quorum size for
phase~2; merging the two is left for future work.
Generalized Paxos and EPaxos address an orthogonal issue, allowing
non-sequenced decisions.

\textbf{Information dispersal.}
Rabin~\cite{Rabin} introduced the \emph{Information Dispersal Algorithm}
(IDA), which encodes a file of size $F$ into $n$ fragments of size $F/k$
each, so that any $k$ fragments suffice for reconstruction, achieving
optimal storage efficiency.
Cachin and Tessaro~\cite{AVID} introduced \emph{Asynchronous Verifiable
Information Dispersal} (AVID), the first protocol to guarantee both
availability and integrity of dispersed data in an asynchronous Byzantine
network; subsequent work by Alhaddad et al.~\cite{AVIDOptimal} reduced the
communication cost to near-optimal.
Most recently, \emph{eAID}~\cite{eAID} introduces \emph{elastic} IDA for
the crash-fault setting, using larger codewords to support both quorum
elasticity and post-dissemination pruning.

\FFFP leverages the entire line of IDA work, and specifically incorporates
eAID into \FP, thereby achieving quorum elasticity and post-dissemination
pruning.

\textbf{Erasure coding in consensus.}
\emph{RS-Paxos}~\cite{RS-Paxos} is the first protocol to integrate
Reed--Solomon erasure coding~\cite{Reed-Solomon} directly into Paxos,
replacing full-copy replication with coded fragments to reduce network and
storage cost by over 50\%, at the cost of tolerating fewer failures unless
the quorum size is increased.
\emph{CRaft}~\cite{CRaft} applies the same idea to Raft and recovers the
original fault-tolerance level by falling back to full replication when the
number of healthy servers drops below a threshold.
\emph{HRaft}~\cite{HRaft} mitigates the performance cliff of CRaft by
replenishing coded chunks in healthy servers rather than switching to full
replication.
\emph{FlexRaft}~\cite{FlexRaft} goes further by dynamically selecting the
optimal coding scheme based on the current number of live servers, provably
minimizing the redundancy ratio at all times.
\emph{Racos}~\cite{Racos} integrates erasure coding with a leaderless
protocol (Rabia) to relieve the leader bottleneck shared by all of the
above.
\emph{Crossword}~\cite{hu2025crossword} introduces adaptive shard
assignment policies, allowing the tradeoff between bandwidth and quorum
size to be adjusted per instance.

\FFFP advances this line of work in three ways: (i)~it incorporates
erasure coding into \FP rather than vanilla Paxos; (ii)~it introduces a
clean criterion for handling quorum elasticity on the fast track; and
(iii)~it leverages eAID's post-dissemination pruning for long-term storage
maintenance.

\textbf{Flexible quorums.}
\emph{Flexible Paxos}~\cite{FPaxos} observes that Paxos is conservative
in requiring majority quorums in \emph{both} phases: safety demands only
that the phase-1 and phase-2 quorums \emph{intersect}, enabling a family
of asymmetric configurations (e.g., a large phase-1 quorum with a small
phase-2 quorum for high-throughput replication, or the reverse for
high-availability leader election).
Howard and Mortier~\cite{GenConsensus} showed that this insight extends to
a fully abstract formulation of consensus based on immutable state, of
which Paxos, Fast Paxos, and Flexible Paxos are all special cases, and
that further weakening of the quorum requirements is achievable.
\emph{WPaxos}~\cite{WPaxos} exploits flexible quorums in the wide-area
setting, using small phase-2 quorums of geographically co-located nodes to
reduce cross-datacenter round trips.
\emph{DPaxos}~\cite{DPaxos} applies a similar idea to edge deployments,
using dynamic local quorums for phase-2 commits and global quorums only for
leader election.

\textbf{Hybrid and non-threshold quorum systems.}
Classical quorum theory~\cite{NaorWool98} establishes the fundamental
tradeoffs among load, capacity, and availability for \emph{threshold}
quorum systems, showing that majority quorums are far from optimal in
availability and load.
\emph{Byzantine quorum systems}~\cite{MalkiReiter98} extend this framework
to settings where a minority of servers may behave arbitrarily, requiring
quorum intersection across all possible fault sets.
Hirt and Maurer~\cite{HirtMaurer00} generalize Byzantine quorums to
non-threshold \emph{adversary structures} for multiparty computation.
\emph{Probabilistic quorum systems}~\cite{ProbQuorum} relax strict
intersection to hold only with high probability, enabling sub-linear quorum
sizes at the cost of a small inconsistency probability.

Non-uniform quorums are orthogonal to, and compatible with, the quorum
elasticity in \FFFP; merging the two is left for future exploration.
\section{Conclusion}
\label{sec:conclusion}

We presented \FFFP, a consensus protocol that integrates erasure coding
and quorum elasticity directly into Fast Paxos.
We view \FFFP as a step toward a unified theory of dual-path
consensus, in which the fast and slow paths are co-designed with the
underlying dispersal and quorum machinery to achieve both low latency in
the common case and robust, storage-efficient recovery in the exceptional
case.

Several concrete directions follow from this work.
Integrating \emph{Flexible Paxos}~\cite{FPaxos} and \emph{Fast Flexible
Paxos}~\cite{FFPaxos} with \FFFP's elastic quorums would allow phase-1 and
phase-2 quorums to be sized independently, potentially shrinking the fast
quorum further without sacrificing safety.
Extending the framework to non-threshold adversary structures, as in
Byzantine quorum systems and the Hirt--Maurer model, would support
heterogeneous deployments where nodes differ in reliability or trust.

\newpage
\bibliographystyle{plain}
\bibliography{references}

\newpage
\appendix

\section{Proofs}
\label{app:suppProofs}
Below we outline the proofs for Validity, Total Order, and Data Availability. 

\begin{lemma}
\label{lem:provenance}
Every hash $h \neq ANY$ voted at slot $s$ in any round is $h(v)$ for a value $v$ that some client
proposed for $s$.
\end{lemma}

\begin{proof}
Consider the set of hashes ever voted at slot $s$. A hash enters this set only when an acceptor
votes, and by \Cref{alg:acceptor} an acceptor votes only on $\textsc{ClientFast}(r, s, h, F)$ or
$\phasetwoA(r, s, h, F)$. In the first case $h$ is the hash of the proposing client's own value.
In the second, $h$ is what \Call{Adopt}{$M$} returned: either a hash in
$H = \{val[a][s] : a \in M_k\}$, which is already in the set, or the hash of a proposal a client
sent the leader as a fallback (\Cref{sec:problem}). The set is therefore closed under
$\phasetwoA$ votes and admits new members only from client proposals, so every hash voted at $s$
is the hash of a client value for $s$.
\end{proof}

\begin{theorem}[Validity]\label{thm:validity}
If a value $v$ is decided in slot $s$, then some client proposed $v$ for $s$.
\end{theorem}

\begin{proof}
A decision of $v$ at $s$ follows an observation of $\QF(\phi)$ votes for $h(v)$ in some round, so
$h(v)$ was voted at $s$, and Lemma \ref{lem:provenance} applies. Since $h$ is collision-resistant, the
value behind $h(v)$ is the client value.
\end{proof}

\begin{theorem}[Total order]\label{thm:order}
The decided values form a totally ordered log that is consistent across all correct acceptors.
\end{theorem}

\begin{proof}
Slots are indexed by consecutive integers and each runs an independent instance, so by
\Cref{thm:agreement} every slot has at most one decided value. A correct acceptor's log is therefore
the sequence of decided values ordered by slot index, and any two correct acceptors agree wherever
both have learned a decision. Since acceptors deliver in increasing slot order, their delivered
sequences are prefixes of one another.
\end{proof}

\begin{theorem}[Data availability]\label{thm:availability}
If a value $v$ is decided in slot $s$, then the fragments held by correct acceptors suffice to
reconstruct $v$.
\end{theorem}

\begin{proof}
A decision of $v$ follows an observation of $\QF(\phi) = \EF(\phi) + f$ votes for $h(v)$, so at
least that many acceptors hold fragments for $h(v)$. At most $f$ of them fail, leaving
at least $\EF(\phi) \geq \lceil (f{+}1)/\phi \rceil$ correct acceptors holding at least $\phi$ fragments each, hence
at least $f+1$ distinct fragments. Both cases of the definition of $\QF$ give this bound, so it covers commits on the fast and the classic path. If those acceptors have pruned, Lemma~\ref{lem:pruning} applies
with $|Q_{\mathit{hi}}| \geq \QF(\phi)$ and yields the same bound. Either way the surviving
fragments meet the reconstruction threshold.
\end{proof}

\end{document}